\documentclass[conference]{IEEEtran}
\IEEEoverridecommandlockouts
\usepackage{amsmath,amssymb,booktabs,multirow,graphicx,xcolor,url,longtable}
\usepackage{algorithm}
\usepackage{algpseudocode}
\usepackage[caption=false,font=footnotesize]{subfig}
\makeatletter
\@ifundefined{sf@counterlist}{\def\sf@counterlist{}}
\makeatother
\usepackage[pdfauthor={Anonymous},pdftitle={Making Heterogeneity Count},hidelinks]{hyperref}

\newif\ifisc \isctrue            
\newif\ifappendix
\ifisc \appendixtrue \else \appendixfalse \fi

\newcommand{\BTwoHundred}{1.72}
\newcommand{\PriorDesign}{1.70}
\newcommand{\HomSG}{1.34}
\newcommand{\HetSG}{1.36}
\newcommand{\HetBridged}{1.20}
\newcommand{\SmallSpec}{1.32}
\newcommand{\LargeSG}{1.20}

\newcommand{\FullHet}{1.70}

\newcommand{\HetDelta}{1.3}
\newcommand{\FullDelta}{-1.3}

\newcommand{\BreakEven}{0.80}
\newcommand{\BreakEvenMu}{0.24}
\newcommand{\MuWSE}{0.30}
\newcommand{\HetRobWins}{150}
\newcommand{\HetRobN}{200}
\newcommand{\HetRobMed}{0.02}
\newcommand{\HetRobLo}{-0.03}

\newcommand{\PoolWinSG}{64}
\newcommand{\PoolWinFull}{0}

\newcommand{\Draws}{200}
\newcommand{\PoolSize}{215}

\newcommand{\RandomHundredSG}{1.28}
\newcommand{\HillHundredSG}{1.08}

\newcommand{\NumPlanners}{8}
\newcommand{\NumLLMRuns}{118}
\newcommand{\RunsBeatHom}{6}

\newcommand{\RunsNearOpt}{47}
\newcommand{\RunsHomBest}{47}
\newcommand{\NumEffortRuns}{75}
\newcommand{\NumEffortModels}{7}

\newcommand{\LowEffortSelfStop}{18}
\newcommand{\LowEvalsMin}{5}
\newcommand{\LowEvalsMax}{40}

\begin{document}

\title{Making Heterogeneity Count: Agentic Design-Space Exploration for AI and HPC Systems}

\author{
\IEEEauthorblockN{Kashyap Manjusha}
\IEEEauthorblockA{UIUC, USA\\ kr58@ieee.org}
\and
\IEEEauthorblockN{Murali Emani}
\IEEEauthorblockA{Argonne National Laboratory, USA\\ memani@anl.gov}
}

\maketitle
\thispagestyle{plain}

\begin{abstract}
AI–HPC systems increasingly integrate diverse accelerators, including GPUs, SRAM-based dataflow processors, wafer-scale engines, and RISC-V accelerators, connected through vendor-specific scale-up links and competing scale-out networks. However, when does such heterogeneity improve performance under an equal-power budget, and how sensitive are the conclusions to modeling fidelity? We develop a constraint-aware analytical evaluator that captures vendor-specific connectivity restrictions, inter-partition data-transfer costs, resource sharing across serving phases, latency targets, and wafer-scale decoding performance calibrated against published measurements. Our results show that modeling fidelity can fundamentally change architectural conclusions. The estimated same-generation performance advantage of the best heterogeneous configuration drops from 34\% under a simplified evaluator to just 1.3\% under the full model. Similarly, a previously reported 1.93$\times$  performance result decreases to 1.70$\times$, below the 1.72$\times$  achieved by a homogeneous B200 system. The benefits of heterogeneity are also workload-dependent. Pairing an FP64 GPU solver with a wafer-scale surrogate accelerates coupled AI+HPC workloads by 1.5–2.8$\times$ , while combining GPU prefill with wafer-scale decoding improves LLM serving by 1–4\%. In contrast, training and FP64-intensive kernels perform best on homogeneous systems using their most suitable accelerator. Sensitivity analysis identifies per-layer wafer-scale decoding latency as a critical parameter: large wafer-scale partitions can deliver a 19\% performance gain or incur a 10\% loss. Finally, across 118 LLM agent runs and three stochastic baselines, strong planners identify configurations within 1\% of the homogeneous optimum in fewer than 50 evaluations, matching Bayesian optimization, while weaker planners terminate prematurely. These findings highlight the importance of workload-aware, constraint-aware modeling when evaluating heterogeneous AI–HPC architectures.
\end{abstract}

\section{Introduction}
AI and scientific computing increasingly operate across a fragmented hardware landscape. Compute platforms range from SIMT GPUs~\cite{megatron} and deterministic SRAM-resident dataflow processors~\cite{groq} to wafer-scale engines~\cite{cerebras} and RISC-V accelerators whose on-die Ethernet supports both scale-up and scale-out communication~\cite{tenstorrent}. Interconnects are similarly diverse, spanning vendor-specific scale-up domains (NVLink, Infinity Fabric, and the emerging UALink standard~\cite{ualink}) and competing scale-out networks (InfiniBand, Slingshot~\cite{slingshot}, and Ultra Ethernet~\cite{ultraeth}). Meanwhile, workloads within a single facility exhibit distinct performance bottlenecks. LLM training is dominated by matrix multiplication and all-reduce communication, prefill is primarily compute-bound, and decode is memory-bandwidth-bound. AI-coupled HPC workloads alternate between FP64 solver phases and dense AI inference.

This diversity motivates a natural hypothesis: matching each workload to its most suitable device should enable heterogeneous systems to outperform homogeneous alternatives at equal power. However, evaluating this hypothesis requires more than comparing device-level performance. Models must remain efficient enough to evaluate thousands of configurations while accurately accounting for system-level constraints. Evaluations must also distinguish the benefits of heterogeneity from those of newer hardware, while search methods must navigate a large, combinatorial design space.

Prior work~\cite{archagent2026} used a hierarchical LLM planner and reported a B200 system with a small wafer-scale partition achieving 1.93$\times$ the performance of an H100 reference. We revisit this result using a more comprehensive evaluator and investigate three questions: How does modeling fidelity affect conclusions about heterogeneity? Which workloads benefit from heterogeneous configurations? Which search methods identify the best designs?
We answer them with device archetypes, which are parameterized models of a device class built from a representative product's specifications.

This paper makes the following contributions. 

\begin{itemize} \item We develop an open, constraint-aware analytical evaluator covering seven device archetypes, and twelve fabrics. It enforces 
vendor-specific connectivity restrictions,
 accounts for inter-partition and cross-network transfers, including KV-cache movement in disaggregated serving, time-shares partitions across serving phases, enforces latency targets.
\item We quantify how individual modeling constraints change architectural conclusions. The same-generation advantage of heterogeneity decreases from 34\% to \HetDelta
, while a previously reported design drops from 1.93 to \PriorDesign, below a homogeneous B200 system (Sec.~\ref{sec:corrections}). \item We characterize workload-dependent benefits: coupled AI$+$HPC workloads and disaggregated serving benefit from device specialization, whereas training and FP64 kernels favour homogeneous systems built around their most suitable device (Sec.~\ref{sec:perworkload}--\ref{sec:sg}). \item We evaluate random search, hill climbing, Bayesian optimization, and \NumPlanners{} LLM planner models across seven families and \NumLLMRuns{} agent runs under identical budgets. We further examine the effects of agent hierarchy, model selection, and reasoning effort (Sec.~\ref{sec:search}). \end{itemize}

\section{Background and Related Work}\label{sec:related}
\textbf{Heterogeneous devices and fabrics.} Dataflow processors
keep model weights in on-chip SRAM and execute workloads deterministically~\cite{groq}. Wafer-scale engines integrate tens of gigabytes of SRAM on a single wafer~\cite{cerebras}, while RISC-V accelerators combine numerous small cores with Ethernet connectivity~\cite{tenstorrent}. Scale-up interconnects remain largely vendor-specific, with UALink emerging as an open alternative~\cite{ualink}. Scale-out networks include InfiniBand, Slingshot~\cite{slingshot}, and Ultra Ethernet~\cite{ultraeth}. Consequently, device-to-fabric compatibility is a fundamental design constraint rather than an implementation detail.

\textbf{Analytical and simulation models.} Calculon~\cite{calculon} and LLMCompass~\cite{llmcompass} analytically model transformer training and inference, ASTRA-sim~\cite{astrasim2} simulates collective communication over hierarchical networks, and Timeloop~\cite{timeloop} maps operators onto accelerator dataflows. Collective communication costs are commonly represented using $\alpha$--$\beta$ models~\cite{thakur}. Our approach prioritizes system-level coverage over low-level detail, comparing complete configurations across device catalogs and workload classes while quantifying how modeling inaccuracies affect architectural conclusions.

\textbf{Design-space exploration.} ArchGym~\cite{archgym}, GAMMA~\cite{gamma}, and AutoDSE~\cite{autodse} explore accelerator design spaces using reinforcement learning, genetic algorithms, and bottleneck-guided or Bayesian optimization. These approaches typically target individual accelerators. We include Bayesian optimization with the tree-structured Parzen estimator~\cite{bergstra2011tpe,optuna} as a baseline.

\textbf{Agentic design-space exploration.} TraceDSE~\cite{tracedse} uses an agentic workflow to explore hardware configurations and mappings for heterogeneous edge systems-on-chip, while LLM-Box~\cite{llmbox} employs agents to guide black-box optimization of LLM mappings onto specialized accelerators. ChipNeMo~\cite{chipnemo} and SpecLLM~\cite{specllm} apply LLMs to chip design and specification. Our work differs in scope: agents assemble facility-scale systems from existing devices and fabrics, enforce explicit feasibility constraints on every proposal, and investigate how modeling assumptions influence their conclusions.

\textbf{Disaggregated serving.} DistServe~\cite{distserve} separates prefill and decode across GPU pools, while Splitwise~\cite{splitwise} assigns the two phases to different GPU generations. We extend this perspective by evaluating disaggregation across distinct device architectures.
QuettaSim~\cite{quettasim} simulates cluster-scale LLM serving across more than 100 accelerators and finds that heterogeneous deployments surpass a ``homogeneity wall'' by assigning devices to serving stages. We observe the same mechanism but a small serving gain (1--4\%) once KV transfers and latency targets are charged under a fixed power budget, and we weigh serving against training and FP64 workloads.

\section{Framework Overview}\label{sec:overview}
\begin{figure*}[t]
  \centering
  \includegraphics[width=0.75\textwidth]{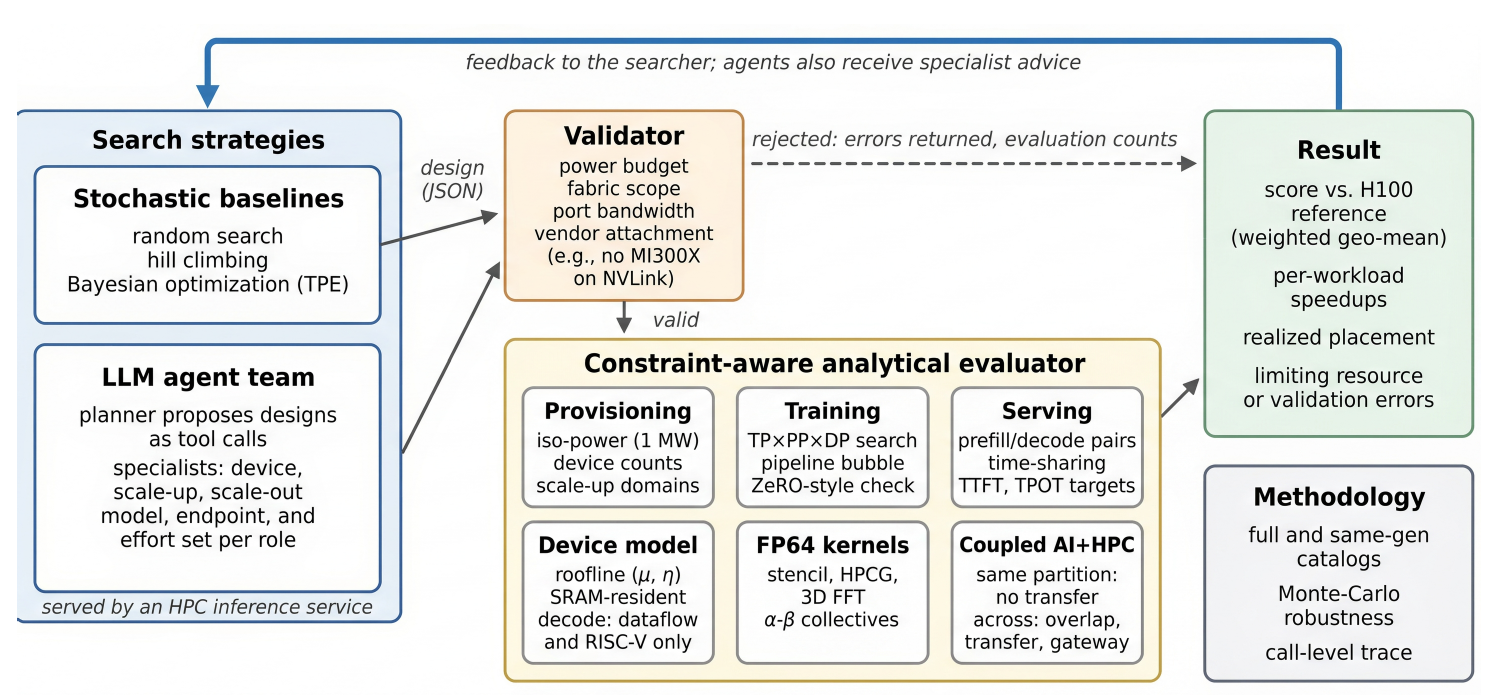}
  \caption{Overview of the design-space exploration framework. Stochastic baselines and an LLM agent team, comprising a planner and device, scale-up, and scale-out specialists, propose system designs. 
  Each agent role can use an independent model and reasoning-effort setting. The validator rejects infeasible designs. 
  The evaluator provisions each design under an equal-power constraint and scores diverse workloads.
  Evaluation results are returned to the search strategies as feedback for subsequent proposals.}
  \label{fig:overview}
\end{figure*}

Figure~\ref{fig:overview} illustrates the framework. Each design comprises a set of partitions, with each partition $p$ specifying a device archetype, scale-up fabric, scale-out fabric, fraction $\phi_p$ of the facility power budget, and a role (\texttt{general}, \texttt{prefill}, \texttt{decode}, \texttt{solver}, or \texttt{ai}). Roles determine workload eligibility: training can use \texttt{general}, \texttt{prefill}, or \texttt{ai} partitions; prefill uses \texttt{general} or \texttt{prefill}; decode uses \texttt{general} or \texttt{decode}; FP64 kernels use \texttt{general} or \texttt{solver}; and coupled workloads can use any partition, although their solver phase requires an FP64-capable device.

The evaluator assigns each workload to the eligible partition, or partition pair
that minimizes its time to solution or maximizes its throughput.
Since \texttt{general} partitions are eligible for all workloads, they weakly dominate specialized roles. We retain specialized roles because agents and baselines use them to express placement preferences, while the evaluator reports the actual placement. 
A role is a placement preference, not a constraint: if a partition is not the fastest eligible host for its intended workload, the evaluator places that workload elsewhere rather than rejecting the design, and it reports the realized placement to the search strategy. A design scores zero only if some workload has no eligible partition.
Network topologies are fixed properties of each fabric archetype; the search selects fabrics, but does not configure their topologies.

\section{Constraint-Aware Analytical Model}\label{sec:model}

\subsection{Provisioning and feasibility}
All systems are provisioned under the same facility power budget. 
Partition $p$ receives a fraction $\phi_p$ of the facility power budget $W$ ($\sum_p \phi_p \le 1$) and $n_p=4\lfloor\phi_p W/(4w_p)\rfloor$ devices (a multiple of four\footnote{We round to multiples of four to approximate board- and node-level packaging.}), where $w_p$ covers the device's thermal design power plus the per-port power of both fabrics. $\phi_p W$ is the power, in watts, allotted to partition $p$.
A partition containing $n_p$ devices is organized into $\lceil n_p/D\rceil$ scale-up domains, each comprising up to $D$ devices directly connected through the scale-up fabric where $D$ denotes the fabric's maximum domain size. Communication between domains is carried over the scale-out network. 

Table~\ref{tab:catalog} summarizes the device archetypes. Before evaluation, a validator checks four feasibility conditions: power allocations do not exceed the facility budget; each fabric is used within its supported scope; scale-up bandwidth does not exceed $1.5\times$ the device's port capability; and proprietary scale-up fabrics connect only to devices from their respective vendors. The vendor restriction, for example, prevents an MI300X from attaching to NVLink. The bandwidth constraint limits UALink, with its 800\,GB/s capacity, to wafer-scale slices. Appendix~\ref{app:catalog} provides the complete parameter set, including port power, price, SRAM bandwidth, and the resulting device-to-fabric compatibility table.

Every device archetype supports at least one feasible configuration, with PCIe Gen5 serving as a universal fallback. Algorithm~\ref{alg:eval} summarizes the evaluation procedure.

\begin{table}[t]
\caption{Device archetypes (dense peak). Values marked $^E$ are estimates; all others are vendor-reported.}
\label{tab:catalog}
\centering\scriptsize
\setlength{\tabcolsep}{3pt}
\resizebox{\columnwidth}{!}{%
\begin{tabular}{@{}lrrrrrl@{}}
\toprule
Device & FP16 TF & FP64 TF & Mem GB/s & Mem GB & SRAM GB & Native scale-up \\
\midrule
H100 & 989 & 34 & 3350 & 80 & 0.05 & NVLink4 (8) \\
B200 & 2250 & 40 & 8000 & 192 & 0.1 & NVLink5 (72) \\
MI300X & 1300 & 82 & 5300 & 192 & 0.26 & Infinity Fabric (8) \\
Dataflow LPU & 188 & -- & -- & -- & 0.23 & RealScale$^E$ (576) \\
Wafer slice ($\tfrac18$) & 15625 & -- & 1600$^E$ & 150$^E$ & 5.5 & UALink$^E$ (64) \\
RISC-V accelerator & 372 & -- & 512 & 32 & 0.21 & Ethernet mesh (32) \\
RISC-V CPU$^E$ & 40 & 10 & 400 & 512 & 0.06 & PCIe Gen5 (8) \\
\bottomrule
\end{tabular}}
\vspace{2pt}
\parbox{\columnwidth}{\scriptsize Scale-out networks attach to any device: InfiniBand NDR (50\,GB/s) and XDR (100\,GB/s), Slingshot-11 (25\,GB/s), Ultra Ethernet (100\,GB/s), and RoCE (50\,GB/s).}
\end{table}

\begin{algorithm}[t]
\caption{\textsc{EvaluateDesign}: constraint-aware evaluation}\label{alg:eval}
\footnotesize
\begin{algorithmic}[1]
\Require design $d=\{p_i\}$, budget $W$, catalog $\mathcal{C}$, attach rules $\mathcal{A}$
\For{each partition $p$ in $d$} \Comment{validate before any evaluation}
  \If{device or fabric $\notin\mathcal{C}$, or fabric scope wrong} \textbf{reject} \EndIf
  \If{$B^{\mathrm{up}}_p > 1.5\,B^{\mathrm{port}}_{c(p)}$} \textbf{reject} \EndIf
  \If{$\mathcal{A}[\mathrm{up}(p)]$ defined and $c(p)\notin\mathcal{A}[\mathrm{up}(p)]$} \textbf{reject} \Comment{vendor lock}\EndIf
\EndFor
\If{$\sum_i\phi_i > 1$} \textbf{reject} \EndIf
\State $n_i \gets 4\lfloor \phi_i W / (4(w^{\mathrm{dev}}_i + w^{\mathrm{up}}_i + w^{\mathrm{out}}_i))\rfloor$ \Comment{iso-power provisioning}
\State $t_{\mathrm{train}} \gets \textsc{BestMapping}(d)$ \Comment{Alg.~\ref{alg:map}}
\State $\Theta_{\mathrm{serve}} \gets \textsc{Serve}(d)$ \Comment{Alg.~\ref{alg:serve}}
\For{$k\in\{\mathrm{stencil},\mathrm{HPCG},\mathrm{FFT}\}$}
  \State $t_k \gets \min_{p:\,F^{64}_p>0}\,\min_{j\ge0} T_k(p, \lfloor n_p/2^j\rfloor)$ \Comment{any sub-partition}
\EndFor
\State $t_{\mathrm{cpl}} \gets \textsc{Coupled}(d)$ \Comment{Alg.~\ref{alg:coupled}}
\State $\rho_k \gets$ speedup vs.\ reference (throughput ratio for serving)
\State \Return $\prod_k \rho_k^{w_k}$ if all $\rho_k>0$ else $0$; ratios; placement; limiting resources
\end{algorithmic}
\end{algorithm}

\subsection{Device and collective models}
Compute and memory execution times follow a roofline model. For a task
that performs $F$ floating-point operations and transfers $M$ bytes to or
from off-chip memory on device $c$, the execution time is determined by
the slower of the compute and memory components:
$T_{\mathrm{task}}=\max\left(\frac{F}{F_c\mu_c},\frac{M}{B_c\eta_c}\right)=\max(T_{\mathrm{comp}},T_{\mathrm{mem}}).$
Here, $F_c$ denotes the dense peak compute throughput at the task's
precision, $B_c$ is the off-chip memory bandwidth, and $\mu_c$ and
$\eta_c$ are the achievable fractions of peak compute throughput and
memory bandwidth, respectively.

Collective communication follows the $\alpha$--$\beta$ model~\cite{thakur}, with per-endpoint injection bandwidth $B=B_f\eta_f$ and latency $\alpha_f$. 
An all-reduce of $S$ bytes over $n$ endpoints costs the cheaper of a ring, which is bandwidth-optimal but pays $2(n-1)$ latencies, and recursive doubling, which pays only $\lceil\log_2 n\rceil$ latencies but sends the full message in every round: $T_{\mathrm{AR}}=\min\bigl(\frac{2(n-1)}{n}\frac{S}{B}+2(n-1)\alpha_f,\;\lceil\log_2 n\rceil(\frac{S}{B}+\alpha_f)\bigr)$, mirroring how MPI and collective libraries choose algorithms by message size. All-to-all and point-to-point transfers use the same $\alpha$--$\beta$ form.

Strong-scaled kernels can run on any power-of-two subset of a partition's devices, ensuring that a larger partition cannot perform worse than a smaller one. The hierarchical all-reduce model first aggregates data within each scale-up domain and subsequently communicates between domains over the scale-out fabric, with a payload of $S/D$. 
We assume non-blocking networks, where every endpoint can simultaneously
inject traffic at its full link bandwidth. Consequently, workloads
classified as bisection-bound, such as the all-to-all transposes in the
3D FFT, are limited by per-endpoint injection bandwidth. We do not model
topology-dependent bandwidth taper or network oversubscription, either
of which could further constrain the bandwidth available to all-to-all
traffic.

\subsection{Training}
We model Llama-70B in BF16 precision with a global batch size of $G=1024$ sequences. For a parallel configuration $\mathrm{TP}\times\mathrm{PP}\times\mathrm{DP}=n$, the training step time is given by $T_{\mathrm{step}}=(T_c+T_{tp}+T_{pp})(1+\beta)+T_{dp}$, where $T_c$ denotes compute time, $T_{tp}$ accounts for the four activation all-reduces of tensor parallelism per layer and microbatch (one in the forward and one in the backward pass for each of the attention and MLP blocks~\cite{megatron}), $T_{pp}$ captures transfers across pipeline-stage boundaries, $\beta$ represents the pipeline bubble, and $T_{dp}$ is the hierarchical gradient all-reduce, of which we assume half overlaps with the backward pass.
Without pipeline parallelism, each replica processes its $G/\mathrm{DP}$ sequences as a single microbatch. With pipeline parallelism, the number of microbatches is $M=\min(G/\mathrm{DP},4\,\mathrm{PP})$, resulting in a 1F1B pipeline bubble of $\beta=(\mathrm{PP}-1)/M$. Model states are replicated when they fit in device memory; otherwise, ZeRO-3 sharding~\cite{zero} is applied, introducing forward and backward parameter all-gathers with a combined communication volume of $1.5\times$ the data-parallel volume.

Compute time is determined by the maximum of the FLOP-based execution time and the time required to stream the model weights from off-chip memory once per microbatch. This memory constraint is particularly relevant for wafer-scale slices. Algorithm~\ref{alg:map} summarizes the mapping procedure.

\begin{algorithm}[t]
\caption{\textsc{BestMapping}: training parallelization}\label{alg:map}
\footnotesize
\begin{algorithmic}[1]
\Require partitions with role in $\{\texttt{general},\texttt{prefill},\texttt{ai}\}$
\For{each eligible partition $p$, $\mathrm{TP}\in\{1,2,4,8\}$, $\mathrm{PP}\in\{1,2,4,8\}$}
  \State $\mathrm{DP}\gets\lfloor n_p/(\mathrm{TP}\cdot\mathrm{PP})\rfloor$; \textbf{skip if} $\mathrm{DP}<1$ or $\mathrm{DP}>G$
  \State $z\gets 16P/(\mathrm{TP}\cdot\mathrm{PP}) + A_{\mathrm{resv}} > C^{\mathrm{mem}}_p+C^{\mathrm{sram}}_p$ \Comment{ZeRO-3 needed?}
  \If{$z$ and $16P/(\mathrm{TP}\cdot\mathrm{PP}\cdot\mathrm{DP}) + A_{\mathrm{resv}} > C^{\mathrm{mem}}_p+C^{\mathrm{sram}}_p$} \textbf{skip} \EndIf
  \State $t\gets T_{\mathrm{step}}(p,\mathrm{TP},\mathrm{PP},\mathrm{DP})$; keep the minimum
\EndFor
\State \Return minimum step time (or $\infty$ if no mapping fits)
\end{algorithmic}
\end{algorithm}

\subsection{Serving}
We assume FP8 inference with 4{,}096-token prompts and a 1:4 prefill-to-decode token ratio, representative of decode-heavy reasoning and agentic workloads; prompt-heavy mixes would shift the balance toward prefill.
Prefill is modeled as compute-bound, whereas decode involves streaming both model weights and the GQA-adjusted KV cache for every generated token. On dataflow and RISC-V mesh devices, where SRAM can accommodate a per-stage weight shard, decode instead operates as a layer pipeline across TP stages. In this mode, token latency comprises the execution time across all TP stages plus a fixed per-layer latency $\lambda$. Sustained throughput requires $k$ batches in flight, with each batch adding its KV cache to the SRAM requirements of every stage.

It is to be noted that we calibrate $\lambda=5.5\,\mu$s to match the reported single-user Llama-70B decode throughput of 2{,}085 tokens/s on wafer-scale slices, consistent with the approximately 2{,}100 tokens/s reported for wafer-scale inference~\cite{cerebrasinference}. 
GPU caches are excluded from this execution mode.

Algorithm~\ref{alg:serve} evaluates every eligible prefill--decode partition pair. When a single partition hosts both phases, its resources are time-shared rather than counted independently for each phase. When separate partitions are used, they operate as a pipeline, and each request's KV cache is transferred to the decode partition, striped across the endpoints of both partitions. 
Every configuration, including the reference, must meet a 2\,s time-to-first-token and a 50\,ms time-per-output-token target, which pair the TTFT limit of the MLPerf Inference Llama-2-70B server scenario with a per-token limit close to its interactive scenario (40\,ms)~\cite{mlperfinf}.

\begin{algorithm}[t]
\caption{\textsc{Serve}: prefill/decode placement under latency objectives}\label{alg:serve}
\footnotesize
\begin{algorithmic}[1]
\Require partitions $P$; model $(P_w,L,h)$; ratio $r_p{:}r_d$; SLOs $\tau_{\mathrm{TTFT}},\tau_{\mathrm{TPOT}}$
\For{$p$ with role $\in\{\texttt{prefill},\texttt{general}\}$}
  \State $\Theta_p(p)\gets\max_{\mathrm{TP}\le D_p}$ prefill rate $\times\lfloor n_p/\mathrm{TP}\rfloor$ s.t.\ TTFT $\le\tau_{\mathrm{TTFT}}$
\EndFor
\For{$p$ with role $\in\{\texttt{decode},\texttt{general}\}$, $\mathrm{TP}\le512$, $b\le128$}
  \If{$p$ is dataflow/RISC-V and $(P_w+\mathrm{KV}(b))/\mathrm{TP}\le C^{\mathrm{sram}}_p$} \Comment{pipelined}
    \State $t\gets\max((P_w{+}\mathrm{KV}(b))/(\mathrm{TP}\,B^{\mathrm{sram}}_p),T_{\mathrm{comp}})+T_{\mathrm{p2p}}(bh)$; latency $\ell\gets\mathrm{TP}\,t+L\lambda$
    \State $k\gets\min(\ell/t,\lfloor(C^{\mathrm{sram}}_p-P_w/\mathrm{TP})\,\mathrm{TP}/\mathrm{KV}(b)\rfloor)$; rate $\gets k\,b/\ell$
  \ElsIf{$(P_w+\mathrm{KV}(b))/\mathrm{TP}\le C^{\mathrm{mem}}_p$}
    \State $T\gets\max(T_{\mathrm{mem}},T_{\mathrm{comp}})+2L\,T_{\mathrm{AR}}(bh,\mathrm{TP})$; $\ell\gets T$; rate $\gets b/T$
  \Else\ \textbf{continue} \EndIf
  \If{$\ell\le\tau_{\mathrm{TPOT}}$} $\Theta_d(p)\gets\max(\Theta_d(p),\mathrm{rate}\cdot\lfloor n_p/\mathrm{TP}\rfloor)$ \EndIf
\EndFor
\For{each eligible pair $(p,q)$}
  \State $\Theta\gets(r_p{+}r_d)/(r_p/\Theta_p(p)+r_d/\Theta_d(q))$ \textbf{if} $p=q$ \Comment{time-shared}
  \State $\Theta\gets\min\bigl(\Theta_p(p)/r_p,\,\Theta_d(q)/r_d,\,\Theta_{\mathrm{KV}}(p,q)\bigr)(r_p{+}r_d)$ \textbf{otherwise} \Comment{KV transfer}
\EndFor
\State \Return the maximum $\Theta$ and its placement
\end{algorithmic}
\end{algorithm}

\subsection{HPC kernels and coupled workloads}
Three FP64 kernels represent distinct communication patterns: a 27-point stencil with halo exchanges, an HPCG-like conjugate gradient solver whose scalar all-reduces become latency-bound at scale, and a 3D FFT involving two all-to-all transpose operations. The coupled workload alternates between an FNO-style surrogate and a stencil solver, exchanging a 4\,GB field in each direction at every step (Algorithm~\ref{alg:coupled}).

The surrogate's 16 batches are distributed across as many tensor-parallel groups as the corresponding partition can accommodate, while the solver is distributed across its assigned partition. The evaluator considers every eligible solver--surrogate partition pair, including co-location. When both phases share a partition, they execute sequentially, and the field remains in device memory. When separate partitions are used, we assume an ensemble of independent fields, allowing the two phases to execute as a pipeline, with the slower phase determining the overall step time. In this case, the field is striped across the endpoints of both partitions.

When the partitions use incompatible networks, communication is routed through 16 gateway ports, which halve the effective bandwidth and introduce an additional latency of 10\,$\mu$s per transfer. These gateway parameters are estimates.

\begin{algorithm}[t]
\caption{\textsc{Coupled}: AI$+$HPC phase placement and transfer}\label{alg:coupled}
\footnotesize
\begin{algorithmic}[1]
\Require partitions $P$; surrogate model; field size $X$
\For{each $p_s$ with $F^{64}_{p_s}>0$ and each $p_a\in P$}
  \If{$p_s=p_a$} $t\gets T_s(p_s)+T_a(p_a)$ \Comment{serial, no transfer}
  \Else
    \State $B\gets\min(B^{\mathrm{out}}_{p_s},B^{\mathrm{out}}_{p_a})\cdot\min(n_{p_s},n_{p_a})$ \Comment{striped}
    \If{$\mathrm{out}(p_s)\neq\mathrm{out}(p_a)$} $B\gets \tfrac12 B^{\mathrm{out}}\cdot16$; $\alpha\gets\alpha+10\,\mu$s \Comment{gateways}\EndIf
    \State $t\gets\max(T_s,T_a)+2(X/B+\alpha)$ \Comment{ensemble pipelining}
  \EndIf
\EndFor
\State \Return the minimum $t$ and its placement
\end{algorithmic}
\end{algorithm}

\subsection{Calibration and verification}\label{sec:calib}
For Llama-70B BF16 training on 1{,}024 H100 GPUs, our evaluator predicts 860 tokens/s per GPU, within the 750--1{,}100 tokens/s range reported for published MLPerf-class runs~\cite{mlperf}. For FP8 decode with TP4 and batch size 32, the predicted throughput is 112 tokens/s per user, compared with reported values ranging from 60 to 150 tokens/s. 




Structural checks verify that increasing partition size never degrades kernel performance, the validator rejects vendor-incompatible device--fabric attachments, disaggregated execution cannot outperform the sum of its individual components, and co-located phases incur no data-transfer overhead.
However, most checks rely on datasheet values or plausibility ranges. End-to-end validation is limited to H100 measurements and a single wafer-scale data point.
We have not yet calibrated MI300X, B200, the newer fabrics, or the coupled workload against measurements; validating them against published MLPerf Inference and training results is future work.

\section{Search Strategies}\label{sec:searchmethods}
\textbf{Baselines.} Random search samples from five predefined role sets,
specifying one to four partitions, their power allocations, and compatible
device--scale-up fabric pairs. Hill climbing starts from a random feasible
design and iteratively modifies a device, fabric, power share, or role, or
splits or merges partitions. It restarts after 20 evaluations without
improvement. Bayesian optimization uses the tree-structured Parzen
estimator~\cite{bergstra2011tpe,optuna}, with ten random initialization
trials over the same design space as random search and scale-up fabric
selection conditioned on device type. All three baselines sample only
compatible device--fabric combinations. Every evaluation, including
rejected proposals and evaluations after restarts, counts toward the
search budget\ifisc~(Algorithm~\ref{alg:hill})\fi.


\ifisc
\begin{algorithm}[t]
\caption{Budget-fair hill climbing with structural moves and restarts}\label{alg:hill}
\footnotesize
\begin{algorithmic}[1]
\Require budget $B$; compatibility $\mathcal{A}$
\While{evaluations $<B$}
  \State draw $d\sim\textsc{RandomCompatible}()$ until score$(d)>0$ \Comment{(re)start}
  \Repeat
    \State $d'\gets d$ with one move: device, scale-up, scale-out, power share, role, split, or merge
    \State evaluate $d'$; \textbf{if} better \textbf{then} $d\gets d'$
  \Until{20 evaluations without improvement or budget spent}
\EndWhile
\State \Return the best design seen
\end{algorithmic}
\end{algorithm}
\fi

\textbf{Evaluator-grounded agents.} The planner LLM receives the design schema, optimization objective, and a device catalog containing hardware specifications and attachment constraints. 
All design proposals are evaluated through explicit evaluator calls, which return the validation outcome, overall score, per-workload speedups, realized device placement, and performance-limiting resources. After every third valid evaluation, three specialist agents, covering devices, scale-up fabrics, and scale-out fabrics, review the candidate design and its evaluation. Their recommendations are included in the feedback returned to the planner (Algorithm~\ref{alg:agent}).

The planner can terminate its search before exhausting the evaluation budget. Furthermore, because the budget is checked once per turn, a turn containing multiple evaluator calls may exceed the budget by a small number of evaluations. Unlike the baselines, the planner receives device specifications, per-workload speedups, realized placements, and limiting resources rather than only an aggregate score.

Failed calls caused by rate limits, server errors, or timeouts are retried using exponential backoff. We log latency, token usage, and errors for every call. An inference service deployed on a production HPC facility hosts the open-weight planner models. We use the server's default temperature and top-$p$ settings, allow up to 8{,}000 output tokens per call for every agent role, and specify reasoning effort through the \texttt{reasoning\_effort} request field.

\begin{algorithm}[t]
\caption{Evaluator-grounded agent search with ablation switches}\label{alg:agent}
\footnotesize
\begin{algorithmic}[1]
\Require budget $B$; planner $\pi$; specialists $\{\sigma_{\mathrm{dev}},\sigma_{\mathrm{up}},\sigma_{\mathrm{out}}\}$; switches $\textit{sub}\in\{0,1\}$, cadence $k$, $\textit{fb}\in\{\texttt{full},\texttt{score}\}$
\State context $\gets$ task, schema, catalog specifications, attach rules
\While{evaluations $e<B$}
  \State $\pi$ emits tool calls \textsc{EvaluateDesign}$(d_1),\dots$
  \If{no tool call and $\pi$ stops} \textbf{break} \Comment{early termination}\EndIf
  \For{each $d_j$}
    \State $r\gets$ Alg.~\ref{alg:eval}$(d_j)$; $e\gets e+1$; log $(d_j,r)$
    \State $\hat r\gets r$ if $\textit{fb}=\texttt{full}$ else $\{\mathrm{valid},\mathrm{score},\mathrm{errors}\}$
    \If{$\textit{sub}$ and $r$ valid and $e \bmod k=0$} append $\{\sigma(d_j,r)\}$ to $\hat r$ \EndIf
    \State return $\hat r$ to $\pi$
  \EndFor
\EndWhile
\State \Return best design and trace
\end{algorithmic}
\end{algorithm}

\section{Methodology}\label{sec:method}
\textbf{Objective.} We evaluate each design relative to a homogeneous H100$+$NVLink4$+$IB-NDR system provisioned under the same 1\,MW power budget. Per-workload speedups $\rho_k$ are aggregated using a weighted geometric mean, $\prod_k\rho_k^{w_k}$ with $\sum_k w_k{=}1$, weights 0.25 for training, 0.30 for serving, 0.10 each for stencil, HPCG, and FFT, and 0.15 for the coupled workload. A design that cannot execute a workload receives a score of zero. Each workload is evaluated as if it had exclusive access to the system, using its fastest eligible partition. Consequently, capacity allocated to partitions unavailable to a given workload remains idle for that workload. In addition to the aggregate score, we report per-workload results (Sec.~\ref{sec:perworkload}).

\textbf{Catalogs.} 
We evaluate two hardware catalogs. The full catalog includes all seven
device archetypes and twelve fabrics in Table~\ref{tab:catalog}. The
same-generation catalog excludes B200 and NVLink5, the only components
representing a GPU generation newer than the H100 reference and MI300X.
This comparison isolates the benefits of heterogeneity from those of
adopting a newer GPU generation. It represents a Hopper/MI300X-class GPU
environment rather than a strictly iso-generation comparison, retaining
2024--2025 non-GPU devices and fabrics, including the wafer-scale engine,
UALink, and InfiniBand XDR.

Under the previous evaluator, the best same-generation design allocated
28\% of power to MI300X and 72\% to wafer-scale slices (denoted 28/72,
GPU share first), outperforming homogeneous MI300X by 34\%. We quantify
heterogeneity relative to the best homogeneous design in each catalog:
MI300X for the same-generation catalog and B200 for the full catalog.


\textbf{Robustness.} We assess sensitivity to modeling uncertainty over
\Draws{} independent parameter draws, perturbing device efficiencies
($\mu_c,\eta_c$) and fabric bandwidth efficiencies by $\pm$20\%, and
fabric latencies by factors sampled from $U(0.8,1.25)$. These ranges
reflect the spread in published H100 training throughput for 70B models.
For each draw, we re-evaluate a pool of \PoolSize{} feasible designs and
the reference system using identical perturbed parameters
(Algorithm~\ref{alg:robust}, Appendix~\ref{app:catalog}). The pool
includes the best design from each baseline run, random feasible designs,
all feasible homogeneous designs, and a sweep of two-partition
GPU$+$wafer-scale designs with wafer-scale power shares ranging from
1\% to 98\%, ensuring coverage of narrow optimal regions.

\textbf{Search budgets.} Each baseline runs with three seeds at 12, 25, 50, 100, and 1{,}000 evaluations. Each LLM planner runs with three seeds at 50 evaluations on the same-generation catalog, with one model filling every agent role. The budget is a cap: a planner ends the search early when it replies without proposing a design. 
An evaluator call takes milliseconds, whereas a planner turn takes seconds, allowing stochastic baselines to perform substantially more evaluations within the same wall-clock budget. We nevertheless compare methods by evaluation count, as this provides a consistent basis for comparison when the analytical evaluator is replaced by a slower, higher-fidelity simulator.

\section{Results}\label{sec:results}

\subsection{Effect of the modeling rules}\label{sec:corrections}
\begin{table}[t]
\caption{Best homogeneous and two-partition GPU$+$wafer-scale scores and corresponding wafer-scale power shares under progressively refined modeling constraints.}
\label{tab:ladder}
\centering\scriptsize
\setlength{\tabcolsep}{3pt}
\resizebox{\columnwidth}{!}{%
\begin{tabular}{@{}p{0.38\columnwidth}ccc ccc@{}}
\toprule
 & \multicolumn{3}{c}{Same generation} & \multicolumn{3}{c}{Full catalog} \\
\cmidrule(lr){2-4}\cmidrule(l){5-7}
Evaluator & Hom. & Het. & $\Delta$ & Hom. & Het. & $\Delta$ \\
\midrule
\csname @@input\endcsname table_transfer
\bottomrule
\end{tabular}}
\end{table}

Table~\ref{tab:ladder} progressively introduces modeling constraints and
re-optimizes the wafer-scale power share. The best same-generation design
under the previous evaluator allocated 72\% of power to wafer-scale slices
and outperformed homogeneous MI300X by 34\%. Incorporating more accurate
collective selection, sub-partition execution, pipeline and ZeRO-3
communication costs, in-flight KV-cache capacity, and inter-partition
transfers reduces the advantage to 20\%. Calibrating wafer-scale decode
and correcting surrogate scaling further reduces it to \HetDelta\%.
The final rows highlight sensitivity to individual assumptions: removing
decode calibration restores a 19\% gain at 67\% wafer-scale allocation,
whereas assuming single-endpoint transfers eliminates the advantage over
homogeneous MI300X.

Three mechanisms explain most of these changes. First, HPCG's
latency-bound all-reduces benefit from recursive doubling and
sub-partition execution, increasing homogeneous MI300X performance from
1.08$\times$ to 1.29$\times$ the reference. Second, accounting for
in-flight KV caches and inter-partition transfers reduces the serving
speedup of the 72/28 design from 3.05$\times$ to 2.48$\times$.
Per-layer decode latency further limits the benefit of larger
wafer-scale partitions. Third, the previous coupled-workload model
restricted the surrogate to four devices regardless of partition size,
while allowing the solver to use the entire partition. Correcting this
asymmetry allows up to 16 tensor-parallel groups and reduces surrogate
execution time on homogeneous MI300X from 299\,ms to 18.7\,ms.

\subsection{Per workload}\label{sec:perworkload}
\begin{table}[t]
\caption{Best homogeneous and best two-partition heterogeneous design per workload at 1\,MW (speedup over H100 reference), each scored alone.}
\label{tab:perworkload}
\centering\scriptsize
\setlength{\tabcolsep}{3pt}
\resizebox{\columnwidth}{!}{%
\begin{tabular}{@{}l l l r l r@{}}
\toprule
 & \multicolumn{3}{c}{Same generation} & \multicolumn{2}{c}{Full catalog} \\
\cmidrule(lr){2-4}\cmidrule(l){5-6}
Workload & Homogeneous & Heterogeneous & $\Delta$ & Homogeneous & $\Delta$ \\
\midrule
\csname @@input\endcsname table_perworkload
\bottomrule
\end{tabular}}
\end{table}

Table~\ref{tab:perworkload} evaluates each workload independently. Heterogeneity benefits the two workloads whose execution phases favour different devices. For the coupled workload, assigning the FP64 solver to GPUs and the surrogate to wafer-scale slices achieves 3.09$\times$ the reference performance, compared with 1.10$\times$ for homogeneous MI300X and 2.12$\times$ for homogeneous B200. Serving improves by 4\% within the same hardware generation and by 1\% with B200, by pairing GPU prefill with wafer-scale decode on an 11\% partition. 
Under the 50\,ms per-token latency target, batched GPU decode from HBM provides higher throughput per watt than SRAM-constrained wafer-scale decode. However, wafer-scale devices deliver substantially higher single-user decode speed (approximately 2{,}085 versus 27 tokens/s), an advantage that would become more valuable under stricter latency requirements.

Under our scoring methodology, workloads confined to a single partition cannot benefit from heterogeneity. Accordingly, training and the FP64 kernels perform best on homogeneous systems. Their preferred devices nevertheless differ: wafer-scale slices for training, MI300X for the stencil whose HBM bandwidth per watt exceeds the H100's and whose FP64 rate keeps it memory-bound where the B200 becomes compute-bound under our single per-device efficiency factor, MI300X or B200 for HPCG, and the RISC-V CPU for the 3D FFT. This highlights the central challenge of facility-level resource allocation: \textit{no single device is optimal across all workloads, yet partitioning the power budget reduces the resources available to each workload.} The aggregate objective therefore balances device specialization against the performance costs of resource fragmentation.

The coupled workload illustrates how effective device specialization can overcome this trade-off. On homogeneous MI300X, the surrogate takes 18.7\,ms per step, compared with 0.5\,ms for the solver, making dense inference on FP64-oriented GPUs the dominant bottleneck. 
In the best same-generation design, 80.5/19.5 (80.5\% of the power on MI300X and 19.5\% on wafer-scale slices, both on InfiniBand XDR; Sec.~\ref{sec:sg}), the surrogate moves to the wafer-scale slices, reducing its execution time to 6.5\,ms, while the solver remains on the MI300X partition\footnote{The 19.5\% allocation is the smallest that provisions 64 wafer-scale slices, sufficient to execute all 16 surrogate batches of the coupled workload concurrently on four-device groups.}  
Exchanging the 4\,GB field in each direction, striped across the 64 endpoints of the smaller partition, adds 1.4\,ms to each step.

This advantage depends on both partitions sharing InfiniBand XDR. When they use different networks, the exchange is routed through gateway ports, reducing the aggregate score from \HetSG{} to \HetBridged{}.

\subsection{Across hardware generations}
\begin{figure*}[t]
  \centering
  \subfloat[Search convergence across hardware catalogs.\label{fig:conv}]{\includegraphics[width=0.58\textwidth]{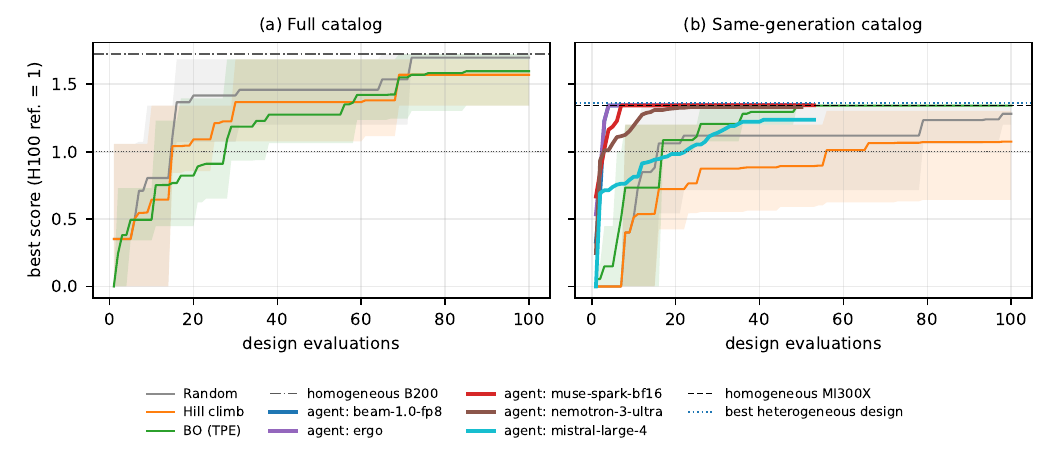}}\hfill
  \subfloat[Per-workload speedups for same-generation configurations.\label{fig:workloads}]{\includegraphics[width=0.38\textwidth]{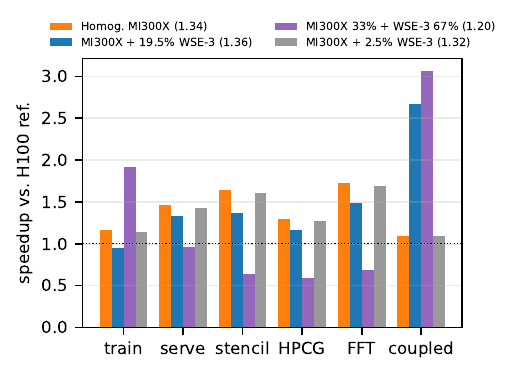}}
  \caption{Search convergence and per-workload performance. (a) Best-so-far score versus evaluation count (mean and range across seeds). Stochastic baselines converge to homogeneous B200 on the full catalog and homogeneous MI300X on the same-generation catalog; only the five highest-mean planners are shown. (b) The wafer-scale partition accelerates the coupled workload while reducing GPU capacity available to other workloads.}
  \label{fig:combined}
\end{figure*}

With the full hardware catalog, all three stochastic baselines converge to a homogeneous B200 configuration (\BTwoHundred) within 1{,}000 evaluations (Fig.~\ref{fig:conv}a, Table~\ref{tab:baselines}). The best heterogeneous configuration adds a 1.5\% wafer-scale partition and achieves a score of \FullHet{}, corresponding to a \FullDelta\% difference relative to the homogeneous system. To assess the robustness of this result, we evaluate a pool of \PoolSize{} feasible designs across \Draws{} perturbed model configurations. The best heterogeneous design outperforms the best homogeneous design in \PoolWinFull\% of the draws.

With the full catalog, all three stochastic baselines converge to
homogeneous B200 (\BTwoHundred) across all seeds within 1{,}000
evaluations (Table~\ref{tab:baselines}); Fig.~\ref{fig:conv}a shows
the first 100. The best heterogeneous design adds a 1.5\% wafer-scale
partition but scores \FullHet, 1.3\% below homogeneous B200. Robustness
tests on 225 feasible designs across \Draws{} perturbed models confirm
this ordering: the best heterogeneous design never outperforms the
best homogeneous design (\PoolWinFull\% of draws).
Heterogeneity offers no advantage with B200 because it already executes
the surrogate efficiently, achieving 2.12$\times$ the reference on the
coupled workload, versus 1.10$\times$ for MI300X. A 64-slice
wafer-scale partition improves this workload by 2.44$\times$ over
homogeneous MI300X, but only 1.26$\times$ over homogeneous B200.
The resulting loss of GPU capacity reduces performance on other
workloads by 9--18\%, yielding a heterogeneous score of 1.55,
10\% below homogeneous B200.



Within the same-generation catalog, homogeneous MI300X scores \HomSG.
The best heterogeneous design allocates 80.5\% of power to MI300X and
19.5\% to wafer-scale slices, with both partitions connected through
InfiniBand XDR, achieving \HetSG{} or a \HetDelta{} improvement over
the homogeneous baseline. The wafer-scale partition handles the
coupled-workload surrogate and serving prefill, while MI300X handles
decode, training, and FP64 kernels (Table~\ref{tab:bottlenecks}).

Figure~\ref{fig:workloads} illustrates this trade-off: the coupled
workload achieves a 2.4$\times$ speedup, while other workloads lose
performance due to reduced GPU capacity. The result is sensitive to
wafer-scale allocation: a 2.5\% share scores \SmallSpec{}, whereas a
67\% share scores \LargeSG. Using a different scale-out network reduces
the 19.5\% configuration's score to \HetBridged{} because field
transfers must traverse a limited number of gateway ports.



\begin{figure}[t]
  \centering
  \includegraphics[width=0.75\columnwidth]{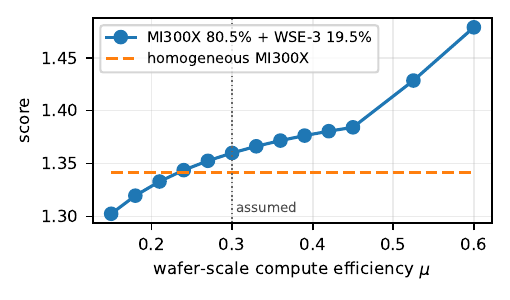}
  
  \caption{Score of the 80.5/19.5 design as the wafer-scale compute efficiency $\mu$ varies; the dotted line marks the assumed value (\MuWSE). The design stays ahead of homogeneous MI300X while $\mu$ is at least about \BreakEvenMu.}
  
  \label{fig:breakeven}
\end{figure}

\begin{table}[t]
\caption{Best homogeneous and best GPU$+$wafer-scale design 
under alternative workload distributions.}
\label{tab:weights}
\centering\scriptsize
\setlength{\tabcolsep}{3pt}
\resizebox{\columnwidth}{!}{%
\begin{tabular}{@{}lcccccc@{}}
\toprule
 & \multicolumn{3}{c}{Same generation} & \multicolumn{3}{c}{Full catalog} \\
\cmidrule(lr){2-4}\cmidrule(l){5-7}
Weights & Hom. & Het. & $\Delta$ & Hom. & Het. & $\Delta$ \\
\midrule
\csname @@input\endcsname table_weights
\bottomrule
\end{tabular}}
\end{table}


The performance advantage of the best heterogeneous design is smaller
than the estimated uncertainty of the analytical model. When efficiency
parameters are perturbed by up to 20\% and communication latencies by up
to 25\%, the 80.5/19.5 design outperforms homogeneous MI300X in
\HetRobWins{} of \HetRobN{} draws, with a median margin of
\HetRobMed{} and a 5th-percentile margin of \HetRobLo. 
Thus, homogeneous MI300X outperforms the heterogeneous design in a considerable fraction of the perturbed model instances.
Across the
full pool of \PoolSize{} designs, however, the overall ranking remains
relatively stable.
The best heterogeneous design in the
pool outperforms the best homogeneous design in \PoolWinSG\% of draws.

Figure~\ref{fig:breakeven} further examines the sensitivity of the results
to wafer-scale efficiency. The heterogeneous advantage disappears when
efficiency falls below approximately \BreakEven{} of the assumed value,
whereas doubling the assumed efficiency increases the gain to 10\%.
Table~\ref{tab:weights} evaluates the impact of alternative facility
workload profiles. For an AI-dominated workload profile, the optimal design
allocates 76\% of the power budget to wafer-scale devices, yielding a
9\% improvement. 
For balanced and HPC-dominated workload profiles, 
however, the
improvement remains below 3\%. When B200 is included in the hardware
catalog, the homogeneous configuration outperforms heterogeneous
alternatives under all three workload weightings.




Table~\ref{tab:bottlenecks} in Appendix \ref{app:catalog} identifies the dominant performance constraint for each workload. Compute throughput limits training, while HBM bandwidth limits decode, the stencil, and HPCG. The 3D FFT is constrained by network injection bandwidth under all-to-all traffic. For the coupled workload, the surrogate phase is the primary bottleneck, with the striped field transfer accounting for approximately one-fifth of its execution time.

\textbf{Implications for facility design.} Heterogeneous procurement is
most promising when a substantial fraction of workloads have phases that
favour different devices, as in surrogate-coupled simulation and
disaggregated inference, particularly when partitions share a common
scale-out network. Its benefits are limited for single-phase workloads,
which execute on one partition and lose resources when the power budget
is divided. In intermediate cases, the outcome depends on hardware
parameters rarely disclosed by vendors, such as per-layer pipeline
latency. Facilities should measure these parameters before relying on
performance models, including ours, to guide procurement decisions.



\section{Effectiveness of Search Methods}
\label{sec:search}

\begin{table}[t]
\caption{Best score of stochastic baselines by budget (mean $\pm$ std over 3 seeds; Zero = share of proposals scoring 0).}
\label{tab:baselines}
\centering\scriptsize
\setlength{\tabcolsep}{3pt}
\resizebox{\columnwidth}{!}{%
\begin{tabular}{@{}llccccccr@{}}
\toprule
Catalog & Method & 12 & 25 & 50 & 100 & 1000 & Zero \\
\midrule
\csname @@input\endcsname table_baselines
\bottomrule
\end{tabular}}
\end{table}

\begin{table}[t]
\caption{LLM planner performance on the same-generation catalog under a
50-evaluation budget. Metrics include best score, 
mean evaluations used, validator rejection rate, prompt and completion
tokens per run across all agent roles, and total model time per run
(minutes).}
\label{tab:planners}
\centering\scriptsize
\setlength{\tabcolsep}{2.5pt}
\resizebox{\columnwidth}{!}{%
\begin{tabular}{@{}lrcrrrr@{}}
\toprule
Planner & Best score & Evals & Rejected & Tokens & Min \\
\midrule
\csname @@input\endcsname table_planners
\bottomrule
\end{tabular}}
\end{table}

\textbf{Stochastic baselines.} On the same-generation catalog (Table~\ref{tab:baselines}), Bayesian optimization identifies the homogeneous MI300X configuration (\HomSG) in every seed within 50 evaluations. At 100 evaluations, random search and hill climbing achieve mean scores of \RandomHundredSG{} and \HillHundredSG{}, respectively. By 1{,}000 evaluations, all three methods converge to the homogeneous configuration in every seed. None discovers the 80.5/19.5 heterogeneous design. A substantial fraction of proposals receive zero scores (52\%--85\%, depending on the method), primarily because every candidate must support all six workloads. Once all methods operate over the same space of compatible device--fabric combinations, Bayesian optimization no longer underperforms random search at smaller budgets.

\begin{figure}[t]
  \centering
  \includegraphics[width=0.75\columnwidth]{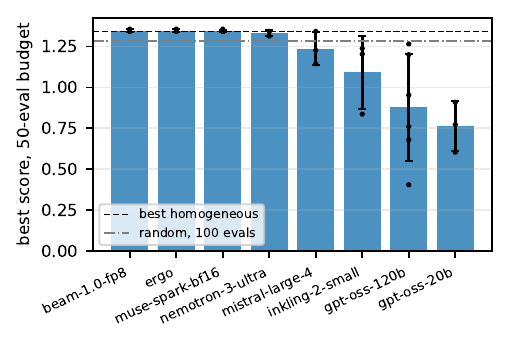}
  \caption{Best score per planner model (bars: mean over seeds; dots: individual runs) vs.\ best homogeneous and random search at 100 evals.}
  \label{fig:planners}
\end{figure}

\textbf{LLM planners.} Table~\ref{tab:planners} and Fig.~\ref{fig:planners} compare \NumPlanners{} planner models from seven model families, with each model assigned to every agent role. Four models achieve mean scores within 1\% of the homogeneous optimum after 50 evaluations: beam-1.0-fp8 and ergo (1.35), muse-spark-bf16 (1.34 across six runs), and nemotron-3-ultra (1.33). The remaining models achieve lower scores: mistral-large-4 (1.24), inkling-2-small (1.09), gpt-oss-120b (0.88), and gpt-oss-20b (0.76).
Across all \NumLLMRuns{} agent runs, \RunsNearOpt{} finish within 1\% of the homogeneous optimum, while \RunsBeatHom{} exceed it by approximately 1\%. However, none discovers the 80.5/19.5 configuration, and the best design found in \RunsHomBest{} runs is homogeneous. Weaker planners also terminate earlier and generate more infeasible proposals.

\begin{table}[t]
\caption{Ablation of agent hierarchy (gpt-oss-120b planner, same-generation catalog, 50-eval budget, 3 seeds).}
\label{tab:ablations}
\centering\scriptsize
\setlength{\tabcolsep}{3pt}
\begin{tabular}{@{}lccr@{}}
\toprule
Configuration & Best score & Evals & Tokens \\
\midrule
\csname @@input\endcsname table_ablations
\bottomrule
\end{tabular}
\end{table}

\textbf{Ablations.} 
The ablation study in Table~\ref{tab:ablations}  evaluates the contribution of the agent hierarchy using
the gpt-oss-120b planner. Removing the specialist agents reduces the mean
number of evaluations before termination to 17 and lowers the average
score from 0.96 to 0.55, indicating that their primary contribution for
this planner is to sustain the search. Omitting bottleneck information from the feedback produces no measurable difference across three seeds,
whereas consulting specialists at every evaluation approximately
doubles token consumption for only a marginal performance gain. These
results apply to a weaker planner that terminates early; we did not
repeat the ablation with a stronger planner, which already exhausts its
evaluation budget.

These findings are specific to gpt-oss-120b, which frequently terminates
the search early. Stronger planners, such as muse-spark-bf16, already
exhaust their evaluation budgets and therefore do not benefit from the
specialists' primary observed contribution of sustaining the search.
Whether specialists improve the design choices of stronger planners
remains an open question.


\begin{table}[t]
\caption{Agent teams evaluation 
Strong: muse-spark-bf16; small: gpt-oss-20b; mixed-family specialists: nemotron-3-ultra, mistral-large-4, beam-1.0-fp8.}
\label{tab:teams}
\centering\scriptsize
\setlength{\tabcolsep}{2pt}
\resizebox{\columnwidth}{!}{%
\begin{tabular}{@{}llrcrrrr@{}}
\toprule
Study & Configuration & Runs & Best score & Max & Evals & Tokens & Min \\
\midrule
\csname @@input\endcsname table_teams
\bottomrule
\end{tabular}}
\end{table}

\textbf{Agent teams.} Table~\ref{tab:teams} examines how assigning different models to the planner and specialist roles affects search performance. A strong planner (muse-spark-bf16) paired with smaller specialists (gpt-oss-20b) achieves a score comparable to an all-strong team (1.34 versus 1.35), while reducing model execution time by 3.5$\times$ (7.5 versus 25.9 minutes per run). Replacing the specialists with models from different families provides no additional benefit (1.34). In contrast, reversing the assignment substantially degrades performance: a smaller planner paired with strong specialists scores 0.98, while a team of smaller models achieves only 0.20.
\textit{These results suggest that search quality depends primarily on the planner's capabilities rather than the strength of the specialist agents.}


\textbf{Information and cost.} The comparison between LLM planners and
stochastic baselines is not strictly equivalent. Planners have access to
device specifications and attachment constraints and receive per-workload
speedups and limiting resources after each evaluation. The baselines, in
contrast, receive only an aggregate scalar score. Planner evaluations are
also substantially more expensive: a planner run requires between 3.3
and 108.7 minutes of model execution time (Table~\ref{tab:planners}),
whereas 1{,}000 Bayesian optimization evaluations take approximately
six seconds with the analytical evaluator. Thus, under equal wall-clock
budgets, stochastic baselines reach the homogeneous optimum well before
the planners complete their searches.

The potential value of LLM planners therefore lies not in their raw search efficiency with a fast analytical model, but in settings where individual evaluations are expensive, such as cycle-level simulation, and where evaluator-generated performance attribution helps explain and interpret the resulting designs.



\textbf{Reasoning effort.} Table~\ref{tab:effort} examines the effect of
reasoning effort across \NumEffortModels{} planner models and
\NumEffortRuns{} runs. Its first effect is on search persistence: all
\LowEffortSelfStop{} low-effort runs of the six models whose outputs
respond to the setting terminate early, after
\LowEvalsMin--\LowEvalsMax{} evaluations. Increasing reasoning effort
improves the scores of four planners by 0.18--0.47, while ergo shows no
response and the gpt-oss models do not benefit. Notably, gpt-oss-120b
scores lower despite a 32-fold increase in output tokens. Reasoning
effort therefore does not compensate for limited planner capability:
muse-spark-bf16 at low effort outperforms both gpt-oss models at every
tested effort level.

\begin{table}[t]
\caption{Reasoning effort evaluation}
\label{tab:effort}
\centering\scriptsize
\setlength{\tabcolsep}{3pt}
\begin{tabular}{@{}lcccr@{}}
\toprule
Planner & Low & Default & Best (level) & Evals, low \\
\midrule
muse-spark-bf16 & 1.07 & 1.34 (xhigh) & 1.35 (medium) & 9 \\
inkling-2-small & 1.02 & 1.09 (high) & 1.34 (xhigh) & 33 \\
inkling-bf16    & 1.10 & 1.23 (high) & 1.28 (max) & 7 \\
mistral-large-4 & 0.85 & 1.24 (high) & 1.32 (medium) & 29 \\
ergo            & 1.35 & --          & 1.35 (low, high) & 50 \\
gpt-oss-120b    & 0.93 & 0.85 (medium) & 0.93 (low) & 8 \\
gpt-oss-20b     & 0.67 & 0.76 (medium) & 0.76 (medium) & 13 \\
\bottomrule
\end{tabular}
\end{table}

These results indicate that increased reasoning effort does not compensate for limited model capability. At higher effort levels, the strongest planners converge toward the homogeneous optimum or a near-equivalent configuration, achieving scores between 1.34 and 1.36.


\section{Lessons for Model-Driven Exploration}\label{sec:lessons}

Three lessons emerge from our results. First, conclusions about
heterogeneity are highly sensitive to modeling assumptions. Each
additional constraint in Table~\ref{tab:ladder} changes the optimal
design, while two parameters lacking direct hardware measurements, 
determine whether wafer-scale
partitions offer an advantage. Search algorithms optimize the evaluator
rather than the underlying hardware and can exploit omitted costs. For
example, before enforcing vendor-specific connectivity constraints,
158 of 280 agent-proposed designs in our early traces (56\%) were
physically infeasible, most commonly due to pairing MI300X devices
with NVLink.

Second, aggregate scores alone rarely expose modeling errors, since infeasible or incorrectly modeled designs can still receive plausible performance estimates. We identified these errors through structural invariants and external review of the evaluator rather than through search results themselves.

Third, agent-based results require careful replication. Identical configurations produced different designs across runs. These findings highlight several requirements for reliable, model-driven design-space exploration: explicit feasibility validation, structural invariants such as monotonic scaling, calibration across every device class being compared, controls for hardware generation, per-workload reporting alongside aggregate scores, and re-validation of previously collected traces whenever the evaluator changes.

\section{Limitations}

The evaluator does not capture switch-level congestion or topology-dependent
bandwidth taper, assumes fixed communication overlap factors, and excludes
activations from SRAM capacity checks. Wafer-scale engines are modeled as
composable one-eighth slices with an estimated off-chip memory tier, and
their decode latency is calibrated against a single published measurement.
Striped transfers assume non-blocking networks, while gateway performance
relies on estimates.

Each workload is evaluated in isolation, although co-scheduling could
further favour heterogeneity. We assume mature software stacks and
calibrated device efficiencies, excluding software porting and
multi-stack maintenance costs. Workload weights represent one facility
profile; Table~\ref{tab:weights} examines three alternatives. Our AI
workloads use a dense 70B-parameter model. Mixture-of-experts models,
increasingly common at frontier scale, require greater memory capacity
and all-to-all expert communication, potentially shifting the balance
between HBM-rich GPUs and SRAM-limited dataflow devices. Evaluating
these workloads remains future work.

Agent performance also depends on the planner model and serving endpoint.
With only three seeds per configuration, planner and reasoning-effort
comparisons indicate trends rather than definitive rankings. The leading
configurations therefore require validation through detailed network
simulation, such as ASTRA-sim~\cite{astrasim2}, and hardware measurements
before informing procurement decisions.

\section{Conclusion}
We present a systematic evaluation of heterogeneity in AI--HPC systems under architectural and operational constraints, including vendor-specific connectivity, inter-partition and cross-network data transfers, KV-cache movement, partition time-sharing, serving latency targets.

Our findings challenge several commonly assumed advantages of heterogeneity. The outcome depends strongly on modeling fidelity: as successive constraints are introduced, the same-generation advantage of the best heterogeneous design falls from 34\% to \HetDelta\%. 
The benefits are also workload-dependent. Workloads with phases that favour different devices, such as coupled AI$+$HPC simulation and disaggregated serving, benefit from heterogeneous configurations, whereas training and FP64 kernels perform best on a homogeneous system built around their most suitable device.
For our facility workload profile, the best heterogeneous and homogeneous designs achieve scores within 2\% of each other in both hardware catalogs. Strong LLM-based planners identify designs within 1\% of the homogeneous optimum in fewer than 50 evaluations, comparable to Bayesian optimization, while weaker planners frequently terminate early. 


Overall, our results indicate that modeling fidelity shapes the conclusions about heterogeneity more strongly than individual device choices, while planner capability has a greater impact on search quality than the complexity of the agent hierarchy.

\section*{Acknowledgment}
AI-tool disclosure: An AI assistant (Opus 5.5) contributed to writing and refactoring the evaluator and search code, drafting and editing the text, and producing the figure scripts. 
This research used resources of the Argonne Leadership Computing Facility, which is a U.S. Department of Energy Office of Science User Facility operated under contract DE-AC02-06CH11357.

\clearpage
\bibliographystyle{IEEEtran}
\bibliography{refs-long}

\ifappendix
\onecolumn
\appendices

\section{Complete Archetype Catalog}\label{app:catalog}

\begin{table*}[h]
\caption{Dominant performance bottlenecks across workloads 
}
\label{tab:bottlenecks}
\centering\scriptsize
\setlength{\tabcolsep}{3pt}
\begin{tabular}{@{}lp{0.30\columnwidth}p{0.20\columnwidth}@{}}
\toprule
Workload & Bound & Detail \\
\midrule
\csname @@input\endcsname table_bottlenecks
\bottomrule
\end{tabular}
\end{table*}

\begin{algorithm*}
    
\caption{Monte-Carlo robustness of design conclusions}\label{alg:robust}
\footnotesize
\begin{algorithmic}[1]
\Require feasible pool $\mathcal{D}$, draws $N$
\State $s^0\gets$ nominal scores; $\mathcal{D}_H,\mathcal{D}_O\gets$ heterogeneous and homogeneous subsets
\For{$t=1\dots N$}
  \State perturb every $\mu_c,\eta_c$ by $U(.8,1.2)$, every $\eta_f$ by $U(.8,1.2)$, every $\alpha_f$ by $U(.8,1.25)$
  \State re-score the reference and all of $\mathcal{D}$ under the same draw, giving $s^t$
  \State $\tau_t\gets\mathrm{Kendall}(s^0,s^t)$; $\Delta_t\gets\max_{\mathcal{D}_H}s^t-\max_{\mathcal{D}_O}s^t$
\EndFor
\State \Return quantiles of $\tau$ and $\Delta$; $\Pr[\Delta>0]$
\end{algorithmic}
\end{algorithm*}

Table~\ref{tab:appx-chips} lists every device parameter used by the evaluator, including the calibrated efficiency factors, Table~\ref{tab:appx-fabrics} lists every fabric
and the devices the validator lets it attach, and Table~\ref{tab:appx-workloads} lists the workload constants, evaluator constants, and LLM decoding settings. Prices are list or street estimates; we use them only to report the cost of a design, never in the objective.

\begin{table*}[h]
\caption{Device parameters (dense peak). Port BW is the device's scale-up port capability used by the validator. $\mu$ and $\eta$ are the compute and memory efficiency factors fixed by calibration. $^E$ marks estimates.}
\label{tab:appx-chips}
\centering\footnotesize
\resizebox{\textwidth}{!}{\csname @@input\endcsname appx_catalog_chips}
\end{table*}

\begin{table*}[h]
\caption{Fabric parameters: per-endpoint unidirectional bandwidth, base latency $\alpha$, maximum scale-up domain, bandwidth efficiency $\eta_f$, and attachable devices.}
\label{tab:appx-fabrics}
\centering\footnotesize
\resizebox{\textwidth}{!}{\csname @@input\endcsname appx_catalog_fabrics}
\end{table*}

\begin{table*}[h]
\caption{Workload, evaluator, and LLM decoding constants.}
\label{tab:appx-workloads}
\centering\footnotesize
\csname @@input\endcsname appx_catalog_workloads
\end{table*}



\begin{table*}[h]
\caption{Execution configuration per workload, 80.5/19.5 same-generation design.}
\label{tab:appx-sg-map}
\centering\footnotesize
\csname @@input\endcsname appx_samegen_mapping
\end{table*}



\fi

\end{document}